# A Formative Evaluation of Techniques for Transparency and Trust in Computational Agents in Air Traffic Control

Rob Procter[1]
Warwick University

Mark Rouncefield
University of Siegen

George De Ath
Exeter University

Elhassan Mohamed
Alan Turing Institute

Richard Everson
Exeter University

Ben Carvell
NATS

Eseoghene Benjamin
Alan Turing Institute

Ed Henderson
Alan Turing Institute

Nick Pepper
Alan Turing Institute

[1]Corresponding author: rob.procter@warwick.ac.uk

## Abstract

While transparency is now widely acknowledged as being essential if users are to be able the assess the trustworthiness of AI systems, less is known about how transparency affords trust and how this transparency-trust relationship is influenced by context. In this article, we report in detail findings from a formative, qualitative evaluation of human-centred transparency techniques applied to computational agents that are being developed to team with Air Traffic Control Officers (ATCOs) in live operations. ATCOs observed two different types of agent in simulated air traffic control (ATC) exercises. Analysis of their comments revealed the ATCOs found the transparency techniques were valuable in as much as they provided resources to make agent conduct observable and intelligible in ways that aligned with their own ways of working. The findings demonstrate that a member-centred rather than a model-centred approach to transparency was sufficient for ATCOs to engage in the process of calibrating agent trustworthiness against what ATCOs would judge to be timely and professionally adequate. They also reveal that important factors for the design of member-centred transparency techniques in a live ATC context include the effort required to make sense of them. We conclude by considering whether these findings generalise to other contexts in which ATCOs would encounter agents, such as when being trained to team with them.

## 1. Introduction

The goal of Air Traffic Control (ATC) is the safe, orderly and expeditious movement of air traffic through controlled airspace and Air Traffic Control Officers (ATCOs) are responsible for making in real-time the decisions that ensure this goal is achieved. In recent years, Air Navigation Service Providers (ANSPs) have become increasingly interested in whether computational, agent-based systems can provide a solution to the challenge of managing growing volumes of air traffic. Project Bluebird[1] is developing agent-based tools and exploring how these can be teamed with ATCOs to assist them in their controlling. The safety-critical demands of ATC make it particularly important to understand the requirements that must be satisfied if agents are to be teamed safely with ATCOs and, in particular, how their conduct can be made transparent so that ATCOs can assess their trustworthiness moment-by-moment, and so determine whether the assistance being offered is appropriate given its context (Procter & Rouncefield, 2025; 2026).

As part of a wider study of trust in ATC, Procter & Rouncefield (under review) examine how ATCOs engage in the ongoing work of calibrating their trust in the current generation of ATC tools; this article addresses the question of trust in the likely next generation of ATC tools, namely computational agents. The literature identifies transparency as the key enabler of users’ trust in AI systems (Miller, 2019; Valle et al., 2022; Malgir et al., n.d.; NIST, 2023; Papagni et al., 2023; Procter et al., 2023):

> *“[Transparency] reflects the extent to which information about an AI system and its outputs is available to individuals interacting with such a system […] Meaningful transparency provides access to appropriate levels of information […] tailored to the role or knowledge of AI actors or individuals interacting with or using the AI system. By promoting higher levels of understanding, transparency increases confidence in the AI system.” (NIST, 2023: 15)*

This article makes three contributions. First, we present the visualisation of relevant aircraft and agent plans as a technique for making an agent’s conduct observable and transparent to ATCOs. Second, we develop a member-centred account of agent transparency: one that explores whether an agent’s conduct can be made sense of in the terms ATCOs themselves use to assess good controlling, extending recent arguments for human-centred approaches to AI transparency (e.g., Shneiderman, 2020). Third, we report in rich detail findings from a formative qualitative evaluation of these transparency techniques in which five ATCOs observed in a total of five Sessions two contrasting agents: Agent A (rule-based) and Agent B (optimisation-based), showing how these techniques enabled ATCOs to actively engage in calibrating their trust and drawing out design implications for ATCO–agent teaming.

---

[1] https://www.projectbluebird.ai/

In the following sections, we set out the conceptual framework that underpins our approach to transparency and its relationship to explainability and interpretability. We then describe the transparency techniques that were implemented, followed by our evaluation methodology and findings. The article concludes with a discussion of the implications of these findings for ATCO–agent teaming and directions for future research.

## 2. Explainability, Interpretability, Transparency and Trust

Ideas as to what constitutes transparency in AI systems have evolved significantly over the past 10 years as AI systems have begun to move out of the research laboratory and into real-world use settings. One consequence is that the focus of research has shifted from model-centred to human-centred transparency, which argues for human-centred approaches to AI transparency that align with domain knowledge, human reasoning, work practices and their associated organisational and social context (Shneiderman, 2020; Smart & Kasirzadeh, 2025; Kathirgamanathan et al., 2026). For example, Fennedy et al. (2025) took a human-centred approach to agent transparency in ATC. Specifically, they interviewed ATCOs about their expectations of agent transparency for achieving eleven different goals, such as calibrate trust, ensure safety, etc. In contrast, our interest lies in exploring techniques for agent transparency that may enable ATCOs to make sense of and assess the trustworthiness of an agent’s conduct when teamed with it in a live ATC context.

Despite the increasing interest in human-centred transparency, it must be acknowledged that there is an absence of consensus on the definitions of explainability and interpretability, terms commonly used when discussing transparency (Doshi-Velez & Kim, 2017; Lipton, 2018; Arrieta et al., 2020; Vilone & Longo, 2020; Longo et al., 2024). We argue that the following definitions due to NIST (2023) are the most consistent with a human-centred transparency approach because they make the significance of the organisational and social context explicit:

> *“Transparency, explainability, and interpretability are distinct characteristics that support each other. Transparency can answer the question of “what happened” in the system. Explainability can answer the question of “how” a decision was made in the system. Interpretability can answer the question of “why” a decision was made by the system and its meaning or context to the user.” (NIST, 2023: 17)*

It follows from these definitions that agent transparency is reflexively bound to the context in which the agent is deployed (Ehasan et al., 2021). Studies of ‘technologies in use’, work practices, and how these are shaped by collaboration and organisational structures (e.g., Clarke et al., 2006) lead us to conclude that ‘context’ and, what this means for human-centred transparency, for example, needs further unpacking. For this, we turn to the notion of ‘members’ methods’ (Garfinkel, 1967; Crabtree et al., 2000; Button et al., 2015), the shared ways by which participants within a setting make sense of what is happening, recognise moment-by-moment what counts as appropriate action and so produce the mundane orderliness of their everyday activities, which for ATCOs means safe, orderly and expeditious transit of aircraft through controlled airspace. Members of a setting or a community of practice (Wenger, 2000) are those who share the everyday knowledge required to act competently in the setting and members’ methods include the ways people make themselves accountable by designing their actions to be understandable by other members. This suggests that properly understanding what context means and the ways in which it shapes ATCOs’ assessments of an agent’s conduct and trustworthiness, including what role members’ methods play, requires taking a member-centred perspective on agent transparency and trust.

Our findings suggest that agent transparency in live ATC can be satisfied if an ATCO is able to determine that the agent is taking into account the ‘right things’ when it recommends a clearance (i.e., instructs a pilot to change the aircraft’s heading or flight level) and is then able to make sense of the clearance the agent proposes in member-centred terms. In any given controlling situation, there may be several possible (safe) solutions, but to an ATCO they may not be equally as good[2]. It follows, then, that the quality of the agent’s decisions may be a decisive factor in how ATCOs work to calibrate the trustworthiness of the agent.

## 3. Transparency Through Visualising Relevant Aircraft and Plans

In this section, we explain how we chose to operationalise the NIST (ibid) definitions of agent transparency for the specific use case of an ATCO teamed with an agent in live ATC. In this context, we argue that the key requirement that agent transparency must satisfy is not what information about the agent can be made available but how it can be presented in a way that is practically intelligible to ATCOs in the situated accomplishment of controlling work. It then follows that agent transparency must be delivered through member-centred techniques that make its conduct inspectable, understandable and relatable in the circumstances in which its conduct is encountered. Explainability concerns making observable aspects of *how* the agent has produced an action and interpretability concerns making available the means through which ATCOs can establish *why* (or *why not*) the action is relevant to the situation at hand.

To be effective, the information these techniques provide must be embedded within the information ecology on which ATCOs rely to make their controlling decisions, in particular, the sector radar display, which presents information about sector traffic, i.e., each aircraft currently in the sector and those that will enter shortly (see Figures 1 & 2 for a summary). The intelligibility of this new information will depend on ATCOs being able to compare it with and assess it against their ongoing understanding of the state of sector traffic that they read off and update from the radar display. Transparency is therefore not a property of the visualisation techniques in and of themselves, but an interactional and situated achievement. ATCOs must be able to make them ‘of a piece’ with the methods by which they are able to recognise what is happening, identify what matters and decide on what actions are appropriate given the current traffic configurations and emerging contingencies. Hence, the meaning and saliency of an agent’s conduct is indexical with respect to the unfolding action presented in the radar display and through which an ATCO makes sense of the sector and manages the aircraft within it.

[2] While safety always takes precedence, ATCOs will also consider orderliness (e.g., the smooth, structured flow of traffic) and expeditiousness (e.g., minimising delays, ‘track miles’ (distance travelled) to reduce fuel burn) when deciding on what clearances to issue.

In ATC, relevant aircraft are defined as the subset of aircraft that materially constrains a selected (i.e., subject) aircraft’s safe and efficient plan. Visualising relevant aircraft was selected as one transparency technique on the grounds that it provides the ATCO with the means to observe what is driving the agent’s plans for the subject aircraft. Visualisation of agent’s plans (the clearances issued) for the subject aircraft was selected as a second transparency technique on the grounds that it provides a way for ATCOs to assess agent actions given their reading of sector traffic. Visualisation of relevant aircraft reveals what the agent is taking into account and was chosen following discussions with ATCOs. Clearances are self-evidently the ‘tools of the ATCOs’ trade’ and are recognisable as such by any member of that community. Hence, neither relevant aircraft nor clearances are model-centred techniques. However, they both have claims for being member-centred and are consistent with our aim to investigate if such techniques are sufficient for ATCOs to assess agent trustworthiness.

## 3.1 Agent A

In the case of Agent A, the rule-based agent, for a given subject aircraft, any aircraft that could pose a risk of a loss of separation[3] are identified as being relevant to it. Agent A’s approach is straightforward: it evaluates each aircraft individually against the subject aircraft and flags those that fall within its safety thresholds. It then decides which of the relevant aircraft is most relevant. Agent A does not plan beyond the next clearance it has decided should be issued. As we will see, however, an ATCO may nevertheless infer from the list of recent clearances issued whether Agent A’s conduct was consistent with having a plan, which is an essential skill for an ATCO (Carvell et al., 2026).

[3] I.e., aircraft coming within 5 nautical miles laterally and 1000 ft vertically of each other.

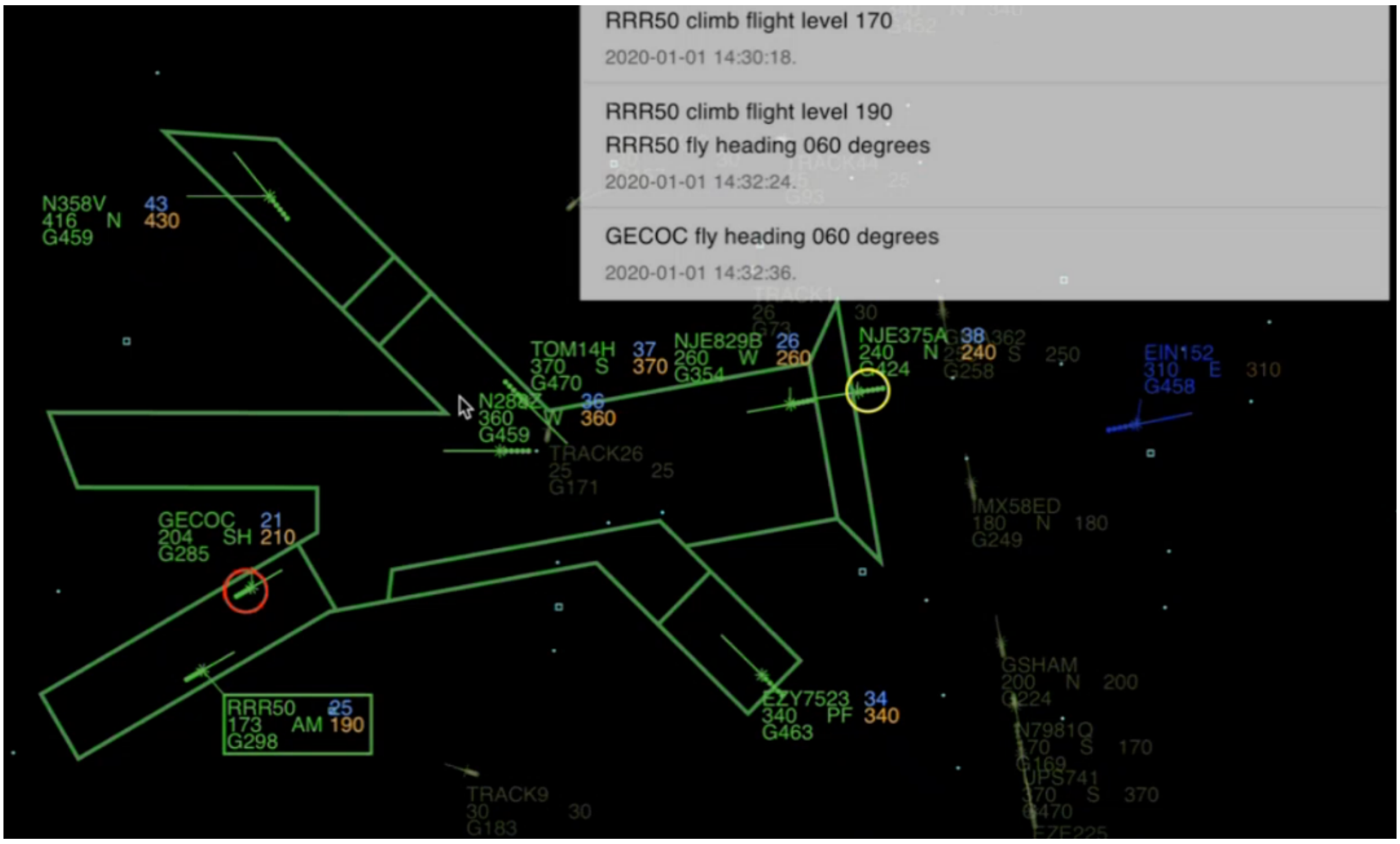

Figure 1: Radar display of Agent A controlling, showing most relevant aircraft **GECOC** (red circle), other relevant aircraft **NJE375A** (yellow circle) for subject **RRR50** (green bounded box) and scrolling list of clearances ordered by recency top right (note date shown is that of the simulation exercise). Each aircraft has a data block, which shows aircraft callsign, exit FL (FL for exiting sector) in blue, current FL in green, intention code (destination or routing), cleared FL (latest clearance issued) in orange, ground speed (knots). FL is given in 100s of feet, so FL390 is 39,000 ft. **GECOC** has been identified as most relevant to **RRR50** because the latter is catching it, albeit slowly, and **GECOC** needs to turn right to follow its plan. **NJE375A** is also relevant because of the possibility that it will be climbing through **RRR50** to reach its exit FL380. Aircraft that will enter the sector (i.e., be ‘incommed’) are show in blue on the right.

## 3.2 Agent B

For Agent B, identifying relevant aircraft is more complex because it attempts to maintain optimal plans for all aircraft in the sector. To do this, Agent B employs a transitive closure algorithm: it first attempts to find the most efficient route for an aircraft in the sector without regard for safety; aircraft that would be unsafe with respect to this plan are then identified as relevant. Additional relevant aircraft are identified transitively with respect to these. Finally, the subject and all relevant aircraft are jointly optimised (Mohamed et al., 2026). Agent B explicitly plans ahead for both subject and relevant aircraft and these plans (i.e., future clearances) can be displayed.

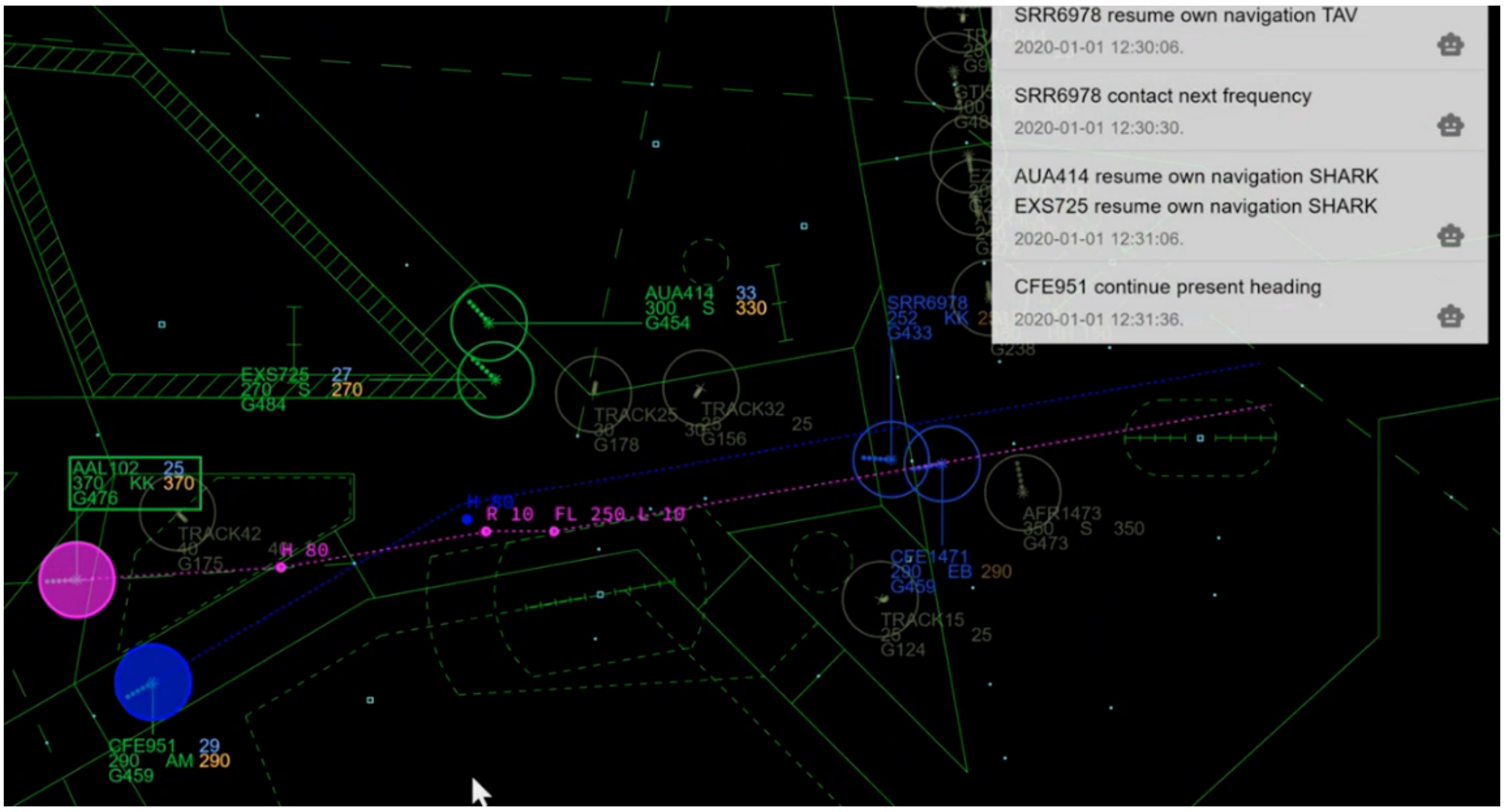

Figure 2: Radar display of Agent B controlling, showing subject aircraft **AAL102** (magenta) and relevant aircraft **CFE951** (blue), agent plan**s** (magenta dotted line) for **AAL102** and (blue dotted line) for **CFE951** and scrolling list of issued clearances ordered by recency (top right). **CFE951** is a relevant aircraft for **AAL102** because the latter must descend through **CFE951** (current and exit FL290) to achieve its exit FL250. The subject and relevant aircraft trajectories are annotated with their future clearances. **AAL102**: H (heading) 80 degrees, R (right) 10 degrees and FL250 once it is past **CFE951**. **CFE951**: H 80 degrees.

### 3.3 Visualising relevant aircraft and plans in a simulated ATC sector

Relevant aircraft and plans were visualised in a simulated ATC sector equipped with the same radar display ATCOs use when they are controlling in the live operational context (Mohamed et al., 2026). The radar display shows sector traffic: aircraft currently in the sector and aircraft that will enter it from adjoining sectors. Each aircraft is represented by a data block containing the information the ATCO needs when deciding what clearances to issue and when. ATCOs are able to probe an aircraft’s heading and predicted trajectory (the straight line projecting forward) 1, 2, 3, 5 or 10 minutes ahead at its current speed. An aircraft’s recent trajectory is displayed by “trail dots”, which show its position over the last five radar sweeps (i.e., 30 seconds: see Figure 1).

For Agent A, relevant aircraft were highlighted on the radar display with red (most relevant) or yellow circles. For Agent B, relevant aircraft were highlighted by solid circles and the trajectories and planned clearances for the subject and all relevant aircraft were also displayed as coloured lines annotated with the clearances that were to be issued when aircraft reached that point in their planned route (Mohamed et al., 2026) (see Figure 2). For both agents, a short, scrolling, time ordered list of clearances issued by the agent was displayed in the top right corner and could be toggled on and off. In the case of Agent B, a display of the agent’s plan for controlling the subject and all relevant aircraft for their entire transit through the sector could also be toggled on and off.

# 4. Methodology

We have conducted a series of workshops as part of a qualitative, formative evaluation of how agent transparency, implemented as visualisation of relevant aircraft and agent clearances, was made sense of by ATCOs. Participants were asked to comment on whether the agents were taking into account the right aircraft when issuing clearances and whether the clearances were intelligible in the context of the state of the traffic in the sector observable through the radar display. Our focus was therefore on the ways in which ATCOs used these transparency techniques for making sense of the agents’ conduct and how this shaped their trust in the agents’ conduct.

Five ATCOs, with between 10 and 25 years’ ATC experience, were recruited to observe three sessions of Agent A and two of Agent B controlling a sector equipped with the transparency techniques described above. Before the sessions began, ATCOs were shown examples of each agent controlling and the underlying concepts of rule-based and optimising agents were explained. ATCOs were allocated to the sessions in pairs (Session 1, Agent A, ATCO 1 & ATCO 2; Session 2 Agent B, ATCO 1 & ATCO 2; Session 3 Agent A, ACTO 1 & ATCO 3; Session 4, Agent A, ATCO 4 & ATCO 5; Session 5, Agent B, ATCO 4 & ATCO 5). A cooperative, concurrent, ‘think-aloud’ procedure (Monk et al., 1993; McDonald et al., 2012; Hertzum, 2024), which is widely used in formative evaluations because of its capacity to deliver rich data about participants’ reactions in real-time (Sweeney et al., 2026) was adopted. Participants were encouraged to comment on and discuss with each other their impressions of how well the transparency techniques succeeded in providing an understanding of agent conduct and the appropriateness of agent decision-making. The agent developers were also present and were able to respond to questions posed by the participants. Each session lasted between 50 minutes and one hour, was chaired by a facilitator and recorded (screen and audio). After the workshops, retrospective sessions were held with some participants to obtain clarification and further comments.

A transcript of each session was generated automatically by Teams and transcription errors repaired by listening back to the recordings. The corrected transcripts were then read through several times and analysed by two of the authors using inductive thematic analysis (Majumdar, 2019; Williams & Moser, 2019) to reveal and develop the key findings.

# 5. Findings

In this section, we present an analysis of the sessions organised around three themes: explainability (which aircraft the agents were taking into account), interpretability (whether the agents’ conduct as manifest in the clearances they issued could be made sense of given the information visible in the radar display), and the relationship between transparency and ATCOs’ trust in the agents’ performance. We then examine two further themes that emerged from analysis of the data: modes of ATCO-agent interaction and teaming, and agent transparency requirements beyond the live ATC context. Extracts from the evaluation sessions are identified as (Session #, Agent) (e.g., Session 1, Agent A).

## 5.1 Is the agent identifying the right relevant aircraft?

In this section, our analysis focuses on whether the ATCOs thought the agents identified the relevant aircraft correctly and, if not, what kind of mistakes did the agents make and were the ATCOs able to diagnose the reasons. The issue is not simply whether the agent’s identification of relevant aircraft was right, but whether ATCOs could diagnose the reasons for agent’s choices when they disagreed with it. In these first two extracts, ATCOs queried the aircraft Agent A had identified as relevant (see Figure 3):

> *ATCO 1: “It’s being ultra safe [...]” ATCO 2: “GBMZD is no longer traffic [a relevant aircraft]” ATCO 1: “but it’s considered it initially hasn’t it because of the whole 15 mile* *rule. Now it says EasyJet is not relevant and that’s because it’s established on headings now. Therefore, because the headings can’t deviate” ATCO 2: “That’s technical safety isn’t it.” ATCO 1: “But it still thinks that GBMZD is traffic, which is ultra safe… Because GBMZD is clearly not traffic anymore.” (Session 1, Agent A)*

*ATCO 4: “Generally, it picked out the right, most relevant aircraft.” ATCO 5: “Mostly, yeah.” ATCO 4: “But there were quite a few spurious aircraft which weren’t relevant whatsoever to a few of them, ones that were a lot slower. Way ahead, just no way relevant, and going back to reducing the amount of spurious interactions you get, you want to try and reduce that as much as possible.” (Session 4, Agent A)*

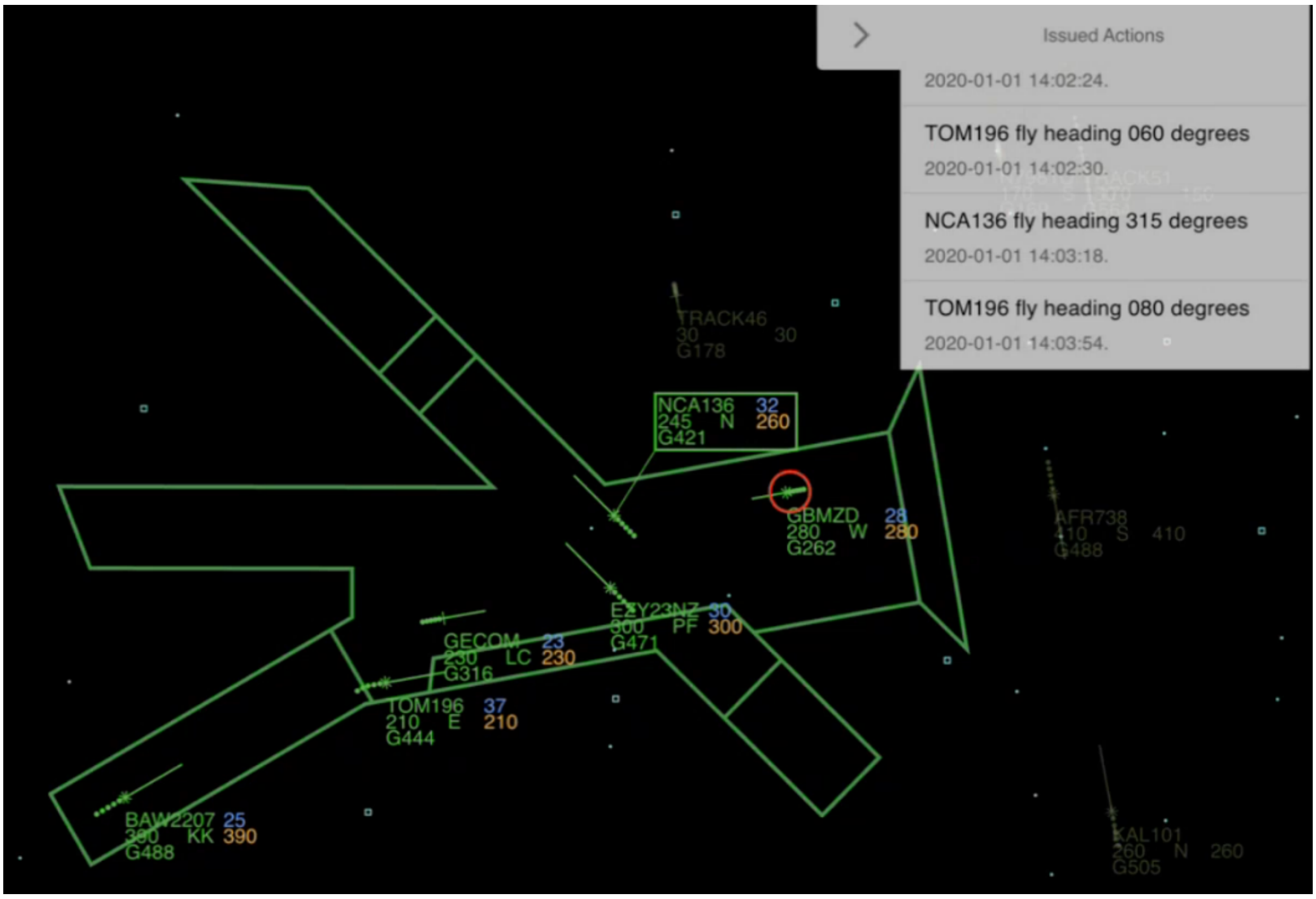

Figure 3: “[Agent A] still thinks that **GBMZD** is traffic [to subject aircraft **NCA136**], which is ultra safe… Because it’s clearly not traffic to **GBMZD** anymore. (Session 1, Agent A, ATCO 1)

The issue here is that ATCOs considered some of the aircraft Agent A identified as relevant to be ‘false positives’. For Agent A, ATCOs found the display of relevant aircraft to be most useful when it changed in ways they could immediately relate to the developing situation and least useful when it was based on possibilities that, in their professional judgement, were too remote in time, speed or geometry. ATCOs wanted relevant aircraft selection to preserve the distinction between traffic that would genuinely influence the agent’s conduct and traffic that in their opinion was only theoretically capable of interacting.

One ATCO diagnosed that one reason for these false positives was that Agent A was being over cautious in its judgement of relevance when aircraft are ‘*cross*ing *tracks*’[4]. To the ATCO, GBMZD had clearly ceased to be relevant to the subject aircraft but Agent A was being over cautious in its interpretation of crossing tracks because it was applying the “15 mile rule”[5]. In this next extract, the ATCOs highlighted another example of this “pessimistic” approach:

> *ATCO 1: “Interestingly, here, where it’s making this mistake, where the Tomjet [TOM196] is the most relevant aircraft and it’s this longitudinal catch up situation and that you can see the catch up now is 22 knots, which is almost nothing compared to their ground speed. It’s a very, very small rate of catch up. And the distance between them is quite substantial, such that that catch up is not going to happen [...] So now the catch up speed is 12 knots, 13 knots, which is basically nothing. That’s like running speed. Yeah, so there’s now zero catch up between these two aircraft, and yet it still thinks that TomJet is the most relevant plane, even though it’s 20 miles ahead.” ATCO 2: “It was never really relevant traffic.” ATCO 1: “No, it was never.” (Session 1, Agent A)*

Here, ATCOs judged that Agent A had been overly cautious about the risk that a faster aircraft following behind a slower one (Tom196) would catch it up (see Figure 4). For the ATCOs, this would not happen because, in their judgement, the rate of catch-up was too slow. These extracts collectively reveal the ways in which visualisation of relevant aircraft enabled ATCOs to diagnose the reasons for Agent A’s “mistakes”.

---

[4] I.e., when one aircraft is going to pass in front of another. The ’12 O’clock arrangement’ refers to the moment of passing, where the crossing aircraft can no longer be relevant because it is now moving away from the other.

[5] The 15 mile rule applies when the aircraft are on crossing tracks: vertical separation must be established 15 miles before the aircraft reached the crossing point, or when the aircraft are 15 miles apart.

For Agent B, relevant aircraft is a transitive property that must be calculated over all aircraft currently in the sector, with the result that Agent B will typically identify more relevant aircraft than Agent A, as Agent B’s developer explained:

> *“Just because the AWC13R is relevant to the RFR812, that’s not enough information really to make all the decisions that Agent B needs to make. Because if you click onto the AWC13R, what we find is the other two aircraft on the East are actually relevant to AWC13R, which means if we were to create plans for all of these, if we were to try and make a plan for the RFR812, we’d have to go. Oh, yeah AWC13R is relevant. What’s relevant to AWC13R these two over here are, which means we need to also take those into account.” (Session 2, Agent B Developer)*

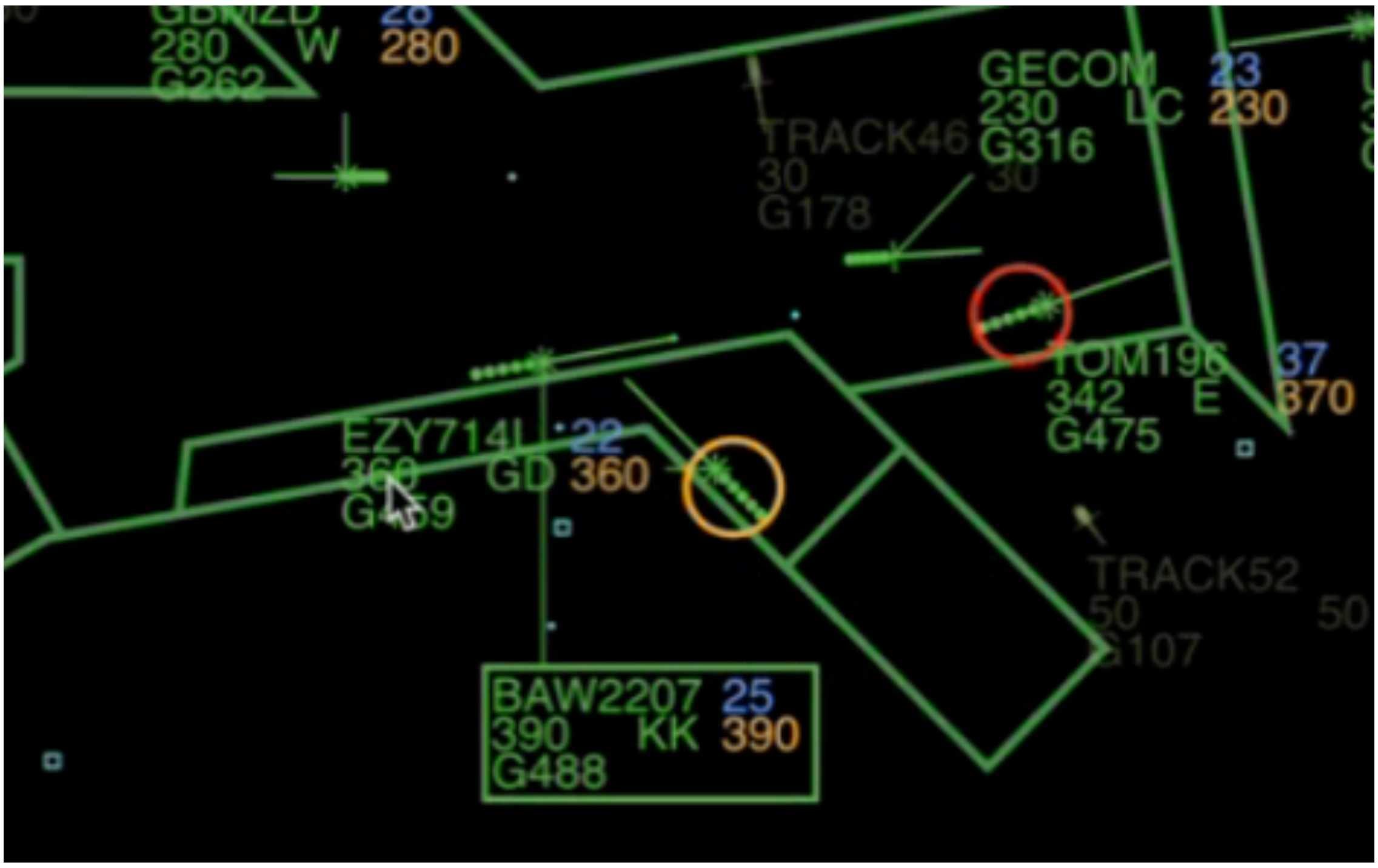

Figure 4: Detail of the radar display showing **TOM196** (TomJet), which Agent A has identified as the most relevant aircraft for subject aircraft **BAW2207**. The groundspeeds are 475 and 488 knots respectively.

Agent B’s identification of relevant aircraft was sometimes found wanting for different reasons to Agent A. In the following exchange, an ATCO and Agent B’s developer discussed the extent to which relevance should persist over time:

> *ATCO 1: “When they cease to be relevant because the EDC064 and the AWC13R are clearly going to cross in the centre of the sector. And so, at the point that they’ve crossed, they cease to be relevant. And yet the magenta line extends all the way through to the southeast.” (Session 2, Agent B)*

> *[Agent B Developer] “The magenta lines just show the expected trajectory of the aircraft rather than when they stop being [relevant].” (Session 2, Agent B Developer)*

> *ATCO 1: “But presumably you could extrapolate and predict that around about here somewhere it will cease to be relevant and therefore the magenta line doesn’t need to extend all the way to the southeast. That’s the point where I think they’ll stop being relevant or when the level change’s taking place, they’ll stop being relevant. So, the BCY364 you could predict that it will stop being relevant again around about the centre of the sector somewhere.” (Session 2, Agent B)*

The ATCO’s suggestion that visualisation of a subject aircraft’s trajectory should terminate when no other aircraft are relevance to it, rather than extending through the entire sector points to a general principle: visualisation should minimise effort required to distinguish current from historical relevance, especially in a live ATC context, where ATCOs must be able to make sense of an agent’s conduct very quickly.

Following the first evaluation session, an ATCO suggested that Agent A’s visualisation of relevant aircraft should distinguish between the types of separation (lateral or vertical) between subject and relevant aircraft:

> *ATCO 1: “In all cases, when flights are relevant to the subject flight, the separation being provided is either vertical [...] or lateral [...] So, once lateral separation is established, the symbol would change from the circle to the perpendicular line, to display the change*

> *in separation state. This also leaves open the future possibility for displaying longitudinal separation (i.e., speed control) as a forward/backward projecting line when we look at that form of separation.” (Session 3, Agent A)*

This suggestion was adopted in time for the second Agent A evaluation session and was commented on favourably:

> *ATCO 1: “I think it’s an improvement, which is that it used to be that all aircraft were highlighted with circles if they were relevant. And now the change that we’ve got is if aircraft be vectored with reference to one another they’re now joined up with the dotted line, which I think helps with the explainability because now you understand that that means they’re laterally separated [...] The other aircraft will still be highlighted with circles. It’s just that whenever two aircraft are being vectored against one another.” ATCO 2: “Otherwise, you can end up with a lot of circles.” ATCO 1: “Yeah, correct.” (Session 1, Agent A)*

This iterative refinement highlights the importance of reducing the effort needed by the ATCO to make sense of the display. The clearances required to ensure lateral and vertical separation may be quite different, so the benefits of being able to distinguish quickly between them are significant. As one of the ATCOs commented post session:

> *ATCO 1: “So I think it boils down to more complex scenarios. That’s really the key here. So if you’ve got three or four aircraft involved in a scenario, then actually you want to know which aircraft have lateral separation established and which aircraft have vertical separation established. And that’s not always obvious from the clearances which are being issued.”*

On the basis of the same principle, the ATCO also made the case for elaborating the coding of relevance further to include catch-up situations.

## 5.2 Is the agent issuing the right clearances?

The ATCOs did not limit their comments to whether the agents’ identification of relevant aircraft was correct. Their focus would frequently shift to the quality of the agent’s controlling, in effect, moving from critiquing what is driving agent conduct to assessing whether that conduct is appropriate. In the case of Agent A, for example:

> *ATCO 1: “But the relevant traffic is definitely helping to explain behaviours. It’s just that [its] behaviours aren’t necessarily always correct.” ATCO 3: “Yes.” (Session 3, Agent A)*

ATCO 1 went on to explain that while relevant aircraft false positives are less likely to pose a safety risk than false negatives, they impose their own penalties:

> *ATCO 1: “Well, that’s better than false negatives, but that’s not optimal and that you could do with designing out the false positives I think ideally [...] If aircraft cross more than 10 minutes apart, then they’re not considered to be relevant based on time estimates. So, if we were to apply that principle where there’s a crossing track if there’s more than 10 minutes at the cross then you can discount it.” ATCO 3: “For me it just seems to make a lot of hard work for yourself [...] if you used intermediate descents you wouldn’t have to vector everything or if you drop things down a bit sooner rather than always go for the optimal descent profile. And just a lot of headings at times actually wasn’t it [...] you might pass but you definitely be there for over controlling.” (Session 3, Agent A)*

In the ATCOs’ assessment, the consequence of these false positives was not that Agent A’s clearances were unsafe but *too* safe: Agent A was displaying conduct they would associate with ‘over controlling’: a plan that, while safe, leads to not only issuing more clearances than necessary for an aircraft to meet its exit coordination but possibly also more ‘track miles’[6]. If a trainee ATCO were to control in this way, they would be at risk of failing the first stage of the training course[7]. However, this particular remark raises questions as to whether ‘good controlling’ for an agent is exactly the same as it is for an ATCO. For the latter, this may involve minimising cognitive load, which may not be a significant factor for an agent. In the next extract, we learn about the consequences of Agent A’s “pessimistic” prediction of longitudinal catch-up (see Figure 4):

> *ATCO 1: “And yet [for BAW2207] to achieve the exit level with flight level 250, it needs to probably start to descend [...] The only level that’s available at the moment is flight level 370 [...] And yet it’s not using flight level 370 because it thinks the TomJet is the most relevant aircraft. I think if you could somehow improve on this pessimistic prediction of longitudinal catch up you’d probably be able to improve your air traffic options. I wonder if what’s going to happen now is that it’s not going to be able to achieve the exit level on BAW2207 because it’s not used flight level 370. If it were to use flight level 370, then it may be able to achieve the exit level, but it’s not going to it could easily cleared up to 370 now.” (Session 3, Agent A)*

[6] Exit coordinations (flight levels and headings) are agreed in advance between ATCOs in adjacent sectors for each aircraft. Missed coordinations make for more work for ATCOs in adjacent sectors. More track miles mean more distance travelled by an aircraft and thus higher fuel ‘burn’.

[7] Passing the first stage of ATCO training is one of the benchmarks that has been set for the project’s agents (Carvell et al., 2026).

The ATCO could see that an aircraft was likely to miss its coordination. While not unsafe, this falls short of the standards expected of an ATCO, who while ensuring safety will also attend to orderly and expeditious controlling of traffic and will try not to cause their ATCO colleagues in adjoining sectors avoidable, additional work.

A persistent critique of Agent A’s conduct was that it left aircraft on headings rather than returning them to own navigation[8]. The ATCOs interpreted this as another instance of Agent A over controlling:

---

[8] When an aircraft enters a sector, usually it will be following its flight plan and be on ‘own navigation’, i.e., responsible for its navigation. While in the sector, the need to maintain minimum separation with other aircraft may lead an ATCO to vector the aircraft, e.g., ‘turn left 10 degrees’. An aircraft on own navigation will automatically correct for effects of wind on their trajectory, whereas a vectored aircraft will not. Hence its trajectory will have to be monitored, which adds to the ATCO’s workload.

> *ATCO 1: “AKK8 it could be back on its own navigation. Now it doesn’t need to be vectored. So conceivably, we’re vectoring it because of ICE503 [which is shown as relevant]. Do you think that’s reasonable? So, we don’t understand why it’s still being vectored. So, we’re not seeing any aircraft identified as relevant in terms of traffic AKK8. And so the question there is why is it not on its own navigation? It’s still not on its own navigation [...]” ATCO 2: “it’s just that you could have gone on own navigation with both of them” ATCO 1: “it’s more over controlling.” ATCO 2: “Yeah.” (Session 1, Agent A)*

ATCO 1’s remark “we don’t understand” identifies a moment of breakdown in the intelligibility of Agent A’s conduct. While rule-based agents like Agent A might be considered relatively easy to understand in model-centred terms (Mohamed et al., 2026), the ATCO nevertheless used a member-centred formulation – ‘over controlling’ – to interpret its conduct. For the ATCOs, what mattered was not whether the agent was following the correct rule but that the agent’s actions were inconsistent with their expectations of what a competent ATCO would do in that situation. The ATCOs also concluded that this conduct was a repeat of previously witnessed instances, revealing that they were beginning to recognise patterns of agent conduct that fell short of controlling standards. Hence, the ATCOs were not simply assessing the agent’s conduct at that moment but calibrating the significance of this repeatable feature of the agent’s behaviour.

The way Agent B identified relevant aircraft also had implications for the quality of its subsequent plans, as Agent B’s developer explained:

> *“What’s relevant to AWC13R these two over here are, which means we need to also take those into account and jointly plan for all four of them at the same time, which is why it’s really important for Agent B to try and get the correct number of interacting aircraft [...] the more interacting aircraft we try and control at the same time, the worse the plans are.” (Session 2, Agent B Developer)*

ATCOs then reflected on the relative merits of the two agents’ approaches to visualisation of their plans:

> *ATCO 1: “[In Agent B] If you just take a simple pair and it shows you the trajectory of your subject aircraft, the one that you highlighted and the trajectory of the aircraft, which are considered to be relevant traffic. If you imagine a complex scenario where you’ve got three or four relevant flights against one flight. Interpreting all of that information in a relatively short amount of time because you know with each radar refresh, it might re-evaluate. It might even re-plan. It might come up even as you’re watching it [...] and then suddenly all the lines move and so it is a lot to interpret [...] this [Agent A] is one way of doing it which is showing you immediately what’s relevant to these planes right now. And then the other one [Agent B] is showing me not only what’s relevant, but what it intends to do about it with all of the other flights and there’s pluses and minuses to both [...] ATCO 3: “You almost want a bit of both, don’t you really?” (Session 2, Agent A)*

In this extract, ATCO 1 compares two ways of making sense of an agent’s conduct. Agent B’s richer, forward-looking view gives more insight, but in complex, fast-changing traffic it becomes hard to make sense of: Agent B may re-plan at each radar refresh, and the ATCO must re-interpret its implications once more. Agent A’s simpler view is quicker to take in but says less about what this agent intends to do. ATCO 3 suggests a hybrid of the two. Taken together, the exchange points to a trade-off between how much visualisation of relevant aircraft and plans reveals and how easy it is to read under time pressure, with neither design clearly better than the other. For both ATCOs, Agent A had the advantage of simplicity, both in how it identifies relevant aircraft and how it planned. In combination, this made its controlling decisions relatively easy to make sense of, though the quality of its clearances fell short:

> *ATCO 1: “Yeah, the explainability problem, I think, is largely resolved now. By highlighting relevant aircraft, I think we’ve pretty much got there.” ATCO 3: “You can see that it’s looking at the right aircraft and you can see that it is taking things into account. So, this gives you some confidence on the basis of what’s planning of its performance.” ATCO 1: “Yes, and its conflict detection is doing well. Its resolution needs a bit of work.” (Session 3, Agent A)*

In the case of Agent B, while the ATCOs acknowledged its advantage over Agent A in presenting complete plans for each aircraft, they also recognised problems with its scalability: too many relevant aircraft generated too many interactions and frequent re-optimisation meant plans could change very quickly, making for a display that would be unreadable in a live ATC context (see Figure 5):

> *ATCO 4: “Because I’ve got 100 other things to do as well. I can’t take that into account. Go like in the ops room, I can right click and it’ll show you its route. That’s quite useful sometimes. You go, oh, where’s it going to go? It’s going to go here, turn. I go, cool, I know that.” ATCO 5: “And that’s about as much information you can take in at a quick glance. Like go there, turn right 5 degrees, descend then, I wouldn’t be able to take all that in along with everything else that’s been done.“ ATCO 4: “Yeah, I mean, so in the context of trying to understand what the AI is doing, it’s very useful. If that was presented to me, for example, while I was controlling it, like, here’s a solution, I say that’s way too much information.” (Session 5, Agent B).*

These remarks suggest that the value of agent transparency depends on context and on how much attention ATCOs would be able to devote to interrogating it. The ATCOs conclude that in real-time ATC use, minimal information that can be absorbed in a glance would works better than detailed visualisations. One of these ATCOs reiterated this point in a post session discussion:

> *ATCO 1: “[Agent B] is trying to display using trajectories and proposed clearances with all of the aircraft in the traffic set, and trying to in a very, very concise condensed format. But air traffic is, unfortunately, quite a complicated task [...] so it becomes clunky to try to understand it all the time. I don’t know which one’s best at the moment. It may be that Agent B would become clearer with greater use if I were to watch it more. It might become clearer, and if it could be decluttered to some extent, it might become clearer. But at the moment, I think it’s very difficult for a human observer to use it… especially given that plans are also continuously changing, being amended. I think they’ll struggle to understand this.”*

In these two final extracts, ATCOs acknowledged that Agent B’s display of plans was powerful but potentially counterproductive for transparency, particularly since Agent B regularly re-optimises its plans. In a live, operational controlling context, there is evidently a tension between detail and transparency, when the visual complexity increases faster than it can be made sense of. In the second extract, the ATCO concedes that this problem might diminish with some re-design and through more experience. ATCO 4’s remark “… in the context of trying to understand what the AI is doing, it’s very useful” suggests that there are other contexts (e.g., training) where that level of detail would not be a problem but would actually be desirable.

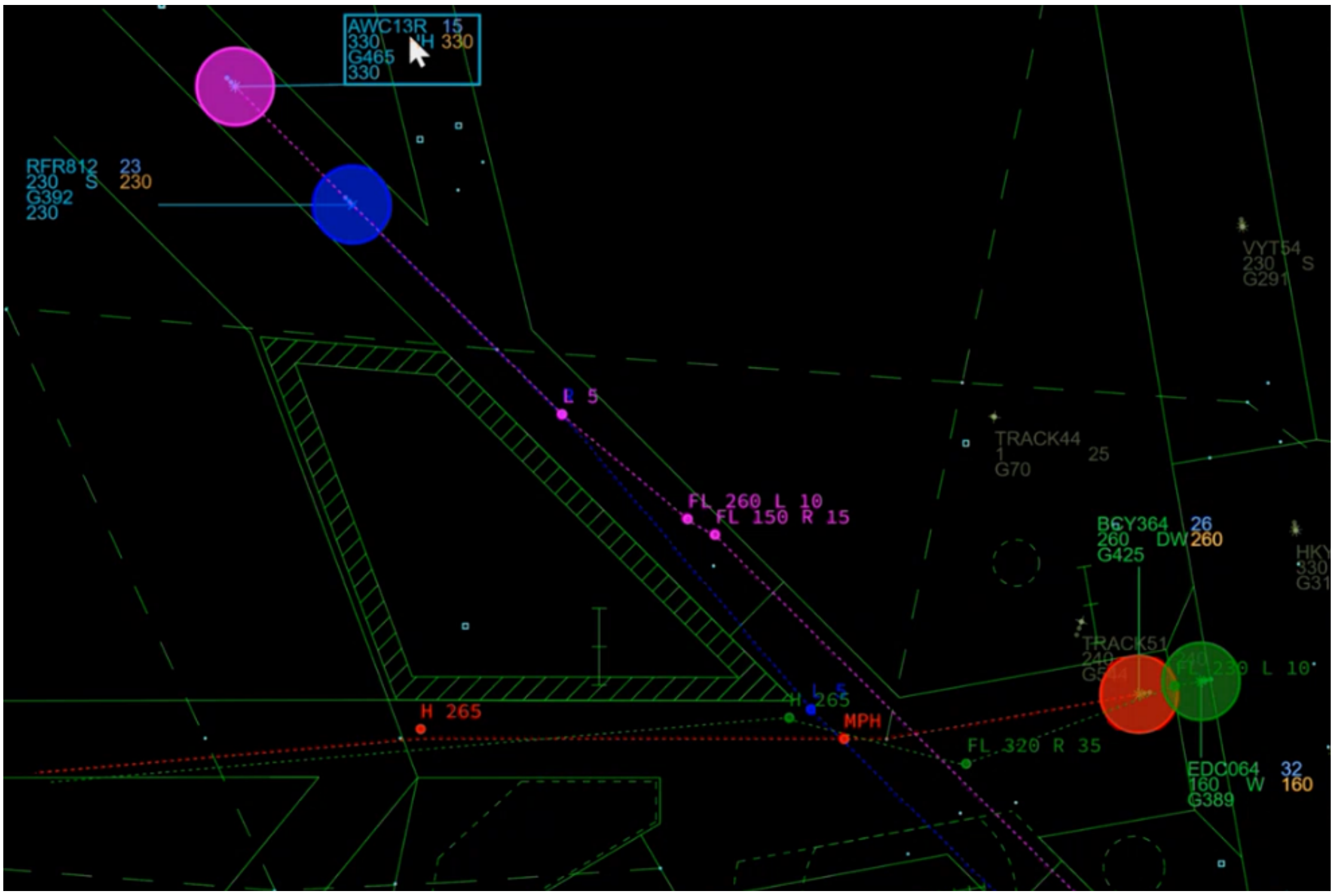

Figure 5: Agent B displaying plans for relevant aircraft **BCY364** (orange lines), **EDC064** (green line), **RFR812** (blue line) and subject aircraft **AWC13R** (magenta line). “I wouldn’t be able to take all that in along with everything else that’s been done.” (ATCO 4)

## 5.3 Transparency and trust

As we noted, NIST (2023) distinguishes two components of agent transparency: explainability answers the question of *how* a decision is made, while interpretability answers *why* it was made and what it means to the user in context. Our findings show that the visualisation of relevant aircraft and agent plans contributed to both. The display of relevant aircraft worked as an explainability technique. It made observable which aircraft each agent was taking into account, and so *how* its decisions were being made. This allowed ATCOs to diagnose apparent errors rather than merely observe them: Agent A’s continued treatment of GBMZD as traffic was traced to an over-cautious application of the 15 mile rule, and its focus on TOM196 to a pessimistic prediction of longitudinal catch-up. The ATCOs’ suggestions, such as ending trajectory lines when relevance ceases and distinguishing lateral from vertical separation, aimed to make this *how* quicker to grasp.

The visualisation of clearances and plans together, supported interpretability, *why* the agent was making decisions but in a member-centred and not in a model-centred way. It enabled ATCOs to judge agent conduct, such as missed exit coordinations and aircraft left on headings, against members’ standards of competent controlling. Where no relevant aircraft accounted for a clearance, interpretability broke down (“we don’t understand”). Agent B’s plans offered a richer basis for interpretation by showing what the agent intended to do, but their complexity and constant re-planning made them hard to interpret under time pressure. In short, relevant aircraft largely resolved explainability, whereas member-centred interpretability depended on plans being sufficiently intelligible to be judged against professional norms.

Our findings emphasise that being able to make sense of an agent’s conduct is not the same as agreeing with it, as the following extract illustrates:

> *ATCO 5: “[Agent B’s] plan [...] is very informative because you can go, well, it’s doing that and you can infer which ones it’s obviously taken into account.” ATCO 4: “That’s very useful to see when you’re trying to figure out what the AI’s thinking. Yeah, maybe a bit overly cautious, I would say, certainly sometimes.” (Session 5, Agent B)*

Here, the plan display makes Agent B’s reasoning available for interrogation, and it is precisely because ATCOs can see what the agent is doing that they are able to judge it “overly cautious”. Transparency, in this sense, is what makes this critique possible. The ATCOs’ critiques were framed in a particular way. In a post workshop session, ATCO 4 compared the two agents:

> *ATCO 4: “Agent A is a very straightforward agent to understand because it has been programmed with the rules of the air traffic game [...] So yes, I’m able to understand pretty much all of the time Agent A’s behaviour and I don’t think there were any exceptions yesterday where I didn’t understand what it was doing. It’s not making what appear to be illogical decisions such as Agent B was demonstrating [...]”*

ATCOs made sense of Agent B’s conduct by critiquing its controlling style: ‘being over cautious’, ‘illogical decisions’, etc., rather than by reference to its internal model. In itself, this is not surprising, given its complexity and ATCOs relative lack of familiarity with it. In principle, Agent A would seem to present less of a challenge when it comes to making sense of its conduct as its internal model was the ‘training college rule book’, which every ATCO has to master. Nevertheless, ATCOs also made sense of Agent A’s conduct by critiquing controlling style: ‘over controlling’, ‘staying too long on headings’, etc. rather than by invoking its internal model. Hence, ATCOs’ critiques of both agents were expressed in terms of how agent conduct deviated from the ways in which the ATCOs would themselves control. In other words, ATCOs were calibrating and re-calibrating their trust in the agents’ conduct not from a model-centred perspective but from a member-centred perspective, just as they would do when working with their ATCO colleagues (Procter and Rouncefield, under review).

This calibration was cumulative. Repeated instances of poor controlling led ATCOs to downgrade their trust in an agent’s conduct:

> *ATCO 2: “I think you also build up a sort of prejudice as the exercise progresses, such that when it [the agent] fails to implement an early plan for a pair of aircraft, you then become a lot more cynical and negative [...] Well, it’s also doing it this time. So, you build up a sort of increasing amount of negativity towards it.” (Session 1, Agent A)*

Early failures coloured how the ATCO interpreted what the agent did later, so that they became more sceptical as the session went on. Trust, then, does not reset with each decision but evolves over time. The ATCO’s remarks also show that trust in an agent’s conduct is framed by the extent to which it aligns with how an experienced ATCO would control (Schon et al., 2025). An agent’s conduct can be transparent and safe, yet still not be trusted if its controlling falls short of these standards.

If transparency is to support this kind of ongoing assessment, relevant aircraft and agent plans must be visualised in ways that are intelligible within the ATCOs’ ongoing work. In particular, they must not impose excessive interpretive effort when presented alongside the rest of the information in the radar display. While the ATCOs found making sense of Agent B’s plans challenging for this reason, they also identified contexts in which such detail could be beneficial:

> *ATCO 1: “The difficulty with the time display [agent plans] is that you’re just adding more clutter to an already quite complicated screen, aren’t you? Is this for the benefit of us trying to understand, you know the people trying to improve upon the workings of the system or is it to demonstrate to an assessor or ultimately the regulator or something like that, decisions made by a machine, is it to improve the system or is it to demonstrate performance.” (Session 2, Agent B)*

The ATCO observes that, because the radar screen is already complicated, a time-based view of what the agent plans to do risks adding clutter rather than helping. Beyond the live environment, however, the ATCO sees two uses for it: for developers and researchers, as a diagnostic tool for understanding and improving how the system works; and for assessors and regulators, as a means of seeing the decisions a machine has made and how well it performs, as part of an assurance or certification process. What counts as adequate transparency therefore depends on who needs to make sense of the agent’s conduct and for what purpose.

## 5.4 ATCO- or agent-driven teaming?

In the sessions reported here, the presentation of agent conduct was driven by the ATCO, who decides which aircraft (i.e., the subject aircraft) to select to see its relevant aircraft. ATCOs were asked whether they thought about the viability of an alternative, agent-driven transparency mode:

> *ATCO 2: “Yeah, a kind of auto-select.” ATCO 1: “Yeah, select the aircraft that’s been given a clearance. One of the difficulties is if [the agent] is giving three clearances at once.*

> *If you could design in some kind of delay, then you do the same. You’d also introduce an element of air traffic realism into it, which is that you can only give one transmission at once, and that way if you said minimum of 10 seconds between each transmission, if you like, so you can give 2 instructions to one aircraft, but you can’t give 2 instructions to different aircraft simultaneously and then each time you gave an instruction that would become the subject aircraft and the relevant aircraft were then highlighted that would certainly be an interesting HMI [human-machine interface] I think.” (Session 1, Agent A)*

With respect to trust, an agent-driven mode of displaying relevant aircraft would support rapid, supervisory interrogation (“why did it do that?”). If an ATCO was teamed with an agent, where the agent is making recommendations about clearances the ATCO could review (Procter & Rouncefield, under review), the ATCO would then have available an account of agent conduct exactly at the moment it would be needed and so be able to decide whether the agent’s clearance was appropriate. We return to this distinction in the Discussion, where we consider how these two modes map onto ATCO–agent teaming use cases.

## 5.5 Transparency and trust beyond a live ATC context

If an agent is teamed with an ATCO in a live ATC context, then visualisations of the agent’s conduct that afford rapid sense-making with minimal effort and interaction are essential (Mohamed et al., 2026). In a training context, however, complexity and interactivity potential are not only possible but highly desirable, as an ATCO remarked in a post session discussion:

> *“So we made a distinction about explanations for an operational context where you’re acting in real-time, and explanations for purposes of training. So that you could learn more about the behaviour of an agent [...] because [...] the track and the clearances wouldn’t be such a distraction because you’ve got time to actually examine it.” (ATCO 1)*

In this extract, the ATCO distinguishes between explanations meant for live operations from explanations meant for training. During real-time ATC, attention is taken up by traffic and clearances, so detailed explanation competes for limited capacity. In training, there is time to study how the agent behaves in depth. This suggests that the right depth and form of explanation depends on the setting, with richer explanations of agent behaviour better suited to offline learning than to the live operational display.

The facilitator suggested that the process of calibrating trust could be accelerated by providing training for ATCOs in agent behaviour:

> *Facilitator: “I think there would be a course, you would have to build on familiarisation.” ATCO 5: “Yeah”. Facilitator: “In order to try and build trust. Understanding what the agent was trying to do, or how it’s trying to do it […] So, I think it would be part of a process ultimately gaining the understanding of how your potential ATCO-agent team worked.” ATCO 5: “Yeah. In which case I think we shouldn’t worry too much about it being complex looking because it is complex, isn’t it? What’s going on here is quite complicated.” Facilitator: “But I think you would have worked out the opportunity of freezing, what’s really going on here or could be back up by a couple of steps. The question is just how many runs would you need in order to give an ATCO sufficient confidence in the behaviour of the agent, knowing what it’s good at and what it’s not as good at, how do we arrive at a good set of training scenarios?” (Session 5, Agent B)*

These remarks reinforce the idea that operational experience of an agent’s conduct needs to be complemented by training in a structured environment in which ATCOs are able to learn what the agent is good at, ‘edge cases’, i.e., situations where it performs less well and why, without the pressure of controlling in the live ATC context. In turn, this suggests that there is a role for more model-centred agent transparency techniques (Mohamed et al., 2026) that can exploit the opportunities for, e.g., pausing, re-winding, and even interrogating model state, that a training context affords.

# 6. Discussion

Our analysis of the workshop transcripts shows how ATCOs’ trust in agents is practically produced, calibrated and re-calibrated through exposure to the agents’ conduct and the ways in which this was made observable and interrogatable. The transcripts reveal how the ATCOs treated the agents’ conduct as accountable (Garfinkel, 1967) by scrutinising relevant aircraft and clearances, relating them to the state of the sector and assessing whether visualisation of relevant aircraft and plans provided the resources they needed for deciding on the appropriateness of these actions against the objectives not only of safety, but also orderliness and expeditiousness. ATCOs recognised that it is possible for an agent to control safely while failing to achieve the secondary objectives of expeditioness and orderliness, so their trust rested less on the safety of the agents’ conduct alone but on whether it was interpretable as appropriate in the context in which it was observed. ATCOs calibrated their trust in the agent in those terms, recognising that an agent can be trusted to control safely, while not displaying the competence that would merit the level of trust that an ATCO would have in a colleague. For the ATCOs, this generally turned on whether the conduct matched the ‘norms’ of good controlling, the shared, situated standards by which ATCOs recognise competent work. The analysis also suggests that the ATCOs used something like the documentary method of interpretation (Garfinkel, 1967): they treated each observed action as evidence of an underlying pattern of competence, or of its absence, and that pattern then shaped how they read the agent’s later actions.

## 6.1 Model- and member-centred transparency

The use of relevant aircraft as an explainability technique supports a stepwise approach to agent transparency. Visualising relevant aircraft enables ATCOs to assess if the agent’s reasoning is attending to the right drivers and constraints – the *how*. Interpretability rests on ATCO’s being able to understand the relationship between what relevant aircraft reveals about the agent’s reasoning and its conduct as revealed by its clearances – the *why*. In principle, Agent A and Agent B present very different challenges to an ATCO wishing to understand that relationship. In the case of the former, the agent’s internal model is close to the rule-based logic with which ATCOs are very familiar; in the case of the latter, the relationship is much more complex, it reveals the set of relevant aircraft being passed to the agent’s internal model, but how the agent arrives at its plans remains black-boxed. Despite this, ATCOs had little difficulty in assessing the conduct of either agent: when an ATCO remarked that an agent was ‘over controlling’ or ‘overly cautious’, they were applying members’ methods – i.e., comparing its conduct against what they or another ATCO would do at that moment and in that situation. These descriptions are members’ categories, and they place the agent’s conduct within the shared standards that make up competent controlling. What the visualisations of relevant aircraft and plans gave the ATCOs, then, was not mechanistic insight into the agent’s model. Instead, they provided a member-centred transparency, making the agents’ conduct accountable in ways that were adequate, for all practical purposes for ATCOs to reason about and assess it with the methods they already use to recognise good and poor controlling. Seen this way and in this context, transparency is less about exposing what happens inside the agent and more about making its conduct accountable in terms that members can apply. The availability of relevant aircraft and plans delivered a member-centred transparency in that it was adequate for ATCOs to reason about and assess agent conduct in ways that were consistent with members’ methods. As Liao & Varshney (2021) observe:

> *“What makes an explanation good—to provide appropriate information that can be understood and utilized—is contingent on the receiver’s current knowledge and their goal for receiving the explanation, among other human factors.”*

## 6.2 Brevity, complexity and effort

The importance of brevity for explainability and interpretability for operational transparency is consistent with findings reported in recent studies: the effort required of ATCOs to make sense of the information presented must be minimised (Valle et al., 2022; Hurter et al., 2022; Fennedy et al., 2025). It might be assumed that Agent A would have an advantage over more complex agents because its conduct is driven by the same rules on which ATCOs are trained. So, it is notable that, with two exceptions (the 12 O’clock arrangement and the 15 mile rule), ATCOs did not reference those rules when making sense of Agent A’s conduct. Also, any advantage that a rule-based agent may have because of the familiarity of its internal model, comes at the cost of inflexibility, which may limit its value when teamed with an ATCO. As they gain experience, ATCOs refine their controlling in ways that improve on the rules (e.g., to reduce track miles and fuel burn), while maintaining safety (Mohamed et al., 2026). Optimisation-based agents, like Agent B, have the potential to control in ways closer to how an experienced ATCO controls and so may make a better choice for ATCO-agent teaming. However, compared to a rule-based agent, an optimising agent generally will identify more relevant aircraft and generate complete plans for several aircraft at a time, rather than one clearance for one aircraft. We saw how ATCOs found the display of Agent B’s plans potentially helpful but also challenging to make sense of in a live ATC context. Suggestions from the ATCOs included adapting the relevant aircraft algorithm and being able to control the time extent of plan visualisation (Mohamed et al., 2026).

### 6.3 Use cases for ATCO–agent teaming

ATCOs’ remarks on whether the display of relevant aircraft and agent plans should be ATCO-driven or agent-driven draw attention to two possible use cases for ATCO–agent teaming (National Academies of Science, Engineering and Medicine, 2022). The two cases differ less in what is displayed than in how the interaction is organised in sequence, i.e., who or what initiates the exchange, what kind of action the display then makes relevant, and how the work of controlling is divided between ATCO and agent. In the ATCO-driven case, the ATCO calls up the display of relevant aircraft as part of their own practical reasoning about the traffic. The agent is used as a probe: its reading of the situation becomes one more resource that the ATCO can draw on, inspect and weigh against their own understanding of the sector, while deciding what to do. Accountability for the controlling decision stays with the ATCO, and the agent’s output is treated as advice, not action. In the agent-driven case, the agent starts the sequence by signalling its intention to act. Assuming there is a delay between that signal and the action being carried out, the visualisation makes the agent’s plan observable and accountable *before* the action takes effect. The ATCO can then exercise oversight: audit the plan against the situated norms of good controlling, and approve, amend or intervene as the situation requires. Here, the ATCO’s role shifts from deciding to supervising, a practice closer to monitoring another ATCO’s work than doing the work oneself. Each use case therefore sets up a different relationship of accountability between ATCO and agent, and each needs the visualisation to support a different kind of members’ work.

## 7. Conclusions, Limitations and Future Work

In a human-centred requirements exercise, Fennedy et al. (2025) sought to gather ATCOs’ opinions on what explanations they would need from agents to satisfy a number of distinct goals, such as calibrating trust, ensuring safety and learning from AI. In contrast, the aim of our study has been to formatively evaluate candidate member-centred, agent transparency techniques: visualisations of relevant aircraft and agent clearances (current and recent in the case of Agent A, recent, current and future in the case of Agent B). What our study has revealed is how ATCOs used these techniques in their ongoing efforts to calibrate the agent’s trustworthiness. To do this, ATCOs applied members’ methods, specifically by assessing agent conduct observable and accountable through the visualisation techniques against professional standards of good controlling, rather than by trying to make sense of the agent’s internal model. Our study also delivered some useful findings of agent conduct in model-centred terms through the conversations it facilitated between ATCOs and agent developers, which helped the latter to diagnose reasons for some of the problematic aspects of agent conduct. ATCOs’ comments have also been helpful for improving the member-centred transparency techniques.

The evaluation of the transparency techniques has revealed them to be compatible with a member-centred approach, that is for the ways in which they make aspects of agent conduct available to ATCOs for inspection and sense-making in the course of their work. Our findings therefore provide further evidence in support of taking a human- rather than model-centred approach to agent transparency, at least in a live ATC context, where agent conduct must be made intelligible for ATCOs as they make sense of the unfolding action presented in the radar display. Our research therefore complements Valle et al.’s (2022) study of the guidelines, principles and criteria for transparent AI systems in ATC, while adding qualitative detail about how this transparency is actually encountered and made use of by ATCOs. Our ongoing studies of AI system transparency requirements in other decision-making contexts suggest that our findings are not unique to ATC, or to real-time decision-making more generally (Procter, Rouncefield & Tolmie, 2023).

Our findings reveal that ATCOs need to trust the agent, but trust is a volatile attribute, produced and revised through ongoing encounters with agent conduct and the techniques provided for making it intelligible. As Valle et al. (2022) observe, inevitably this takes time where “*Complexity of the solutions limits the capacity of the human to understand the explanations in real time.”* (Valle et al., 2022: 8). An important part of that qualitative detail has been to reveal agent transparency does not guarantee trust but provides the resources that enable ATCOs to assess and re-calibrate it. It also demonstrates the role members’ methods play. ATCOs draw on their situated grasp of the state of the sector and its traffic, their professional expectations of competent controlling and their ways of comparing agents’ proposed actions with what they recognise as being appropriate. The significance of agent transparency is, therefore, not that it guarantees trust but that it supports the ongoing, practical accomplishment of trust calibration.

There are ATCO agent transparency contexts, such as training for teaming with agents or incident report writing (Fennedy et al., 2025), where effort and time constraints can be relaxed, opening the way for the exploration of a range of different transparency techniques. Equally, agent developers and ATC regulators will require transparency techniques that are information-rich, interactive and model-centred.

It is important to acknowledge the limitations of this initial study and the consequent need to be cautious about what conclusions may be drawn regarding member-centred transparency techniques. First, the evaluation took place in a simulated ATC environment with replays of agents controlling and so does not reproduce all the factors that are in play in live ATC, such as the importance of ATCOs being able to make sense of the techniques in real-time. Second, the replays presented did not reflect a wide range of sector complexity scenarios. Finally, as an early, formative evaluation, the focus was on ATCOs’ initial encounters with agents. As ATCOs’ lived experience of working with agents accumulates, so the agent ‘biography’ (Slack et al., 2009; Procter et al., 2024) that ATCOs will be able to draw upon will become richer and may lead them to re-calibrate their trust in the agent, just as they do with the tools they currently use (Procter & Rouncefield, under review). The training ATCOs receive in preparation for teaming with agents may also alter the parameters of member-centred techniques (Fennedy et al., 2025). As members of a particular community of practice, ATCOs are trained in its professional vision (Goodwin, 1994), i.e., various different ways of seeing, reading and interpreting cues. Those ways can change over time, for example, when new technologies are introduced. This emphasises how the development of transparency techniques needs to be co-adaptive (Hoffman et al., 2018a), so that they are able to keep pace with ATCOs’ evolving capabilities and expectations.

In future work, we plan to build upon the initial steps reported in this paper, aiming to determine the fitness for purpose of agent transparency techniques in operational, training and engineering contexts (Zou & Borst, 2023). We aim to refine the current transparency techniques, develop and formatively evaluate alternative approaches to transparency (e.g., Zhang et al., 2024) for a wider range of agent types and contexts. Summative evaluations will then be conducted on techniques that are found to be the most promising. A structured, quantitative, summative methodology will then be used to rank transparency techniques for different agent types and contexts (e.g., Hoffman et al., 2018b). Finally, we will also investigate the implications of ATCOs’ training and lived experience, including if, and how, these shape the development of human- and member-centred transparency.

# Ethics

Ethics approval for this study was obtained through the Ethics Committee of the lead academic partner.

# Acknowledgements

We would like to express our thanks to the ATCOs who gave their time to take part in this study. This work was primarily funded by UKRI.

# Data Availability

The authors agree to make data supporting the results or analyses presented in the paper available upon reasonable request and subject to maintaining data subjects' privacy and confidentiality.